\documentclass[aps,pra,twocolumn,superscriptaddress,floatfix]{revtex4-2}
\usepackage{amsmath,amssymb,bm}
\usepackage{graphicx,xcolor}
\usepackage[colorlinks=true,linkcolor=blue!60!black,citecolor=blue!60!black,urlcolor=blue!60!black]{hyperref}

\newcommand{\sg}{\sigma}
\newcommand{\ket}[1]{|#1\rangle}

\newcommand{\bb}[1]{\mathbf{#1}}
\newcommand{\Hc}{\mathrm{H.c.}}

\begin{document}

\title{Decoherence-free interactions between giant atoms in a cavity array beyond the Markov approximation}
\author{Anah\'i Olmedo-Rodr\'iguez}
\affiliation{Instituto de Ciencias F\'isicas, Universidad Nacional Aut\'onoma de M\'exico, Cuernavaca 62210, Mexico}
\author{Rosa Reyes}
\affiliation{Instituto de Ciencias F\'isicas, Universidad Nacional Aut\'onoma de M\'exico, Cuernavaca 62210, Mexico}
\author{Ricardo Rom\'an-Ancheyta}
\affiliation{Centro de Física Aplicada y Tecnología Avanzada, Universidad Nacional Autónoma de México, Boulevard Juriquilla 3001,
76230 Querétaro, Mexico}
\author{Carlos A. Gonz\'alez-Guti\'errez}
\email{carlosgg@icf.unam.mx}
\affiliation{Instituto de Ciencias F\'isicas, Universidad Nacional Aut\'onoma de M\'exico, Cuernavaca 62210, Mexico}

\date{\today}

\begin{abstract}
Two giant atoms, each coupled to a waveguide at several points, can exchange an excitation without losing it to the waveguide when their coupling points alternate (braided atoms). This decoherence-free interaction is established within the Markov approximation, which neglects the travel time of light between the coupling points. We determine what happens beyond this approximation, using the exact single-excitation dynamics of giant atoms coupled to a cavity array. We find that the coupling between the atoms shifts their collective states away from the frequency at which they do not radiate, so that the exchange weakens and slowly decays. For short travel times, we give simple expressions for both effects and the appropriate master equation. This decay can be avoided. A small change in the atomic frequency turns a collective state into a bound state in the continuum, which does not decay. Combined with bound states outside the band, this state allows the two atoms to exchange an excitation indefinitely. With three atoms, two such states form a subspace decoupled from the waveguide, a natural candidate for a protected qubit. The results agree with lattice simulations and are within reach of superconducting circuits.
\end{abstract}

\maketitle

\section{Introduction}
The field of waveguide quantum electrodynamics~\cite{SheremetRMP2023} has been enriched with the introduction of giant artificial atoms since they were first proposed more than a decade ago~\cite{Gustafsson2014,KockumPRA2014, Kockumreview2021}. It is known that a waveguide can mediate excitation exchange between distant point-like atoms while suppressing  their collective decay~\cite{vanLooScience2013}. However, atoms can still radiate, making this mechanism not fully decoherence-free. In contrast, giant atoms coupled at several points of a waveguide allow for destructive interference and the complete simultaneous suppression of collective and individual decay rates ~\cite{KockumPRA2014,VadirajPRA2021}. This is possible when the coupling points of two atoms alternate along the guide, so that each atom samples the field confined by the other~\cite{CarolloPRR2020,Leonforte_2025}. In this
\emph{braided} geometry, the Markov approximation predicts coherent exchange even when all radiative decay rates vanish~\cite{KockumPRL2018}. This decoherence-free interaction (DFI), experimentally confirmed with superconducting qubits~\cite{Kannan2020}, has inspired proposals involving chiral waveguides~\cite{KockumPRA2022}, modulated couplings~\cite{GuoPRA2023}, semi-infinite waveguides, where it also appears for nested atoms~\cite{LiuPRA2026}, two-dimensional arrays~\cite{SoroPRR2024}, giant superatoms~\cite{DuPRL2025}, quantum simulators~\cite{ChenQuantum2026}, and quantum batteries~\cite{YanPRL2026,QiaoPRA2026, YangCharging2026}.

The DFI was established for weak coupling, assuming a  waveguide with linear dispersion and a negligible travel time between coupling points \cite{KockumPRL2018}. These conditions are very restrictive for giant atoms, whose effective size is what makes the interference possible. 
When the travel time is comparable to the atomic lifetime, the decay is no longer exponential \cite{GuoPRA2017,AnderssonNatPhys2019,Ask2019} and the field can remain trapped between the coupling points in bound states in the continuum (BICs) \cite{KockumPRR2020}. Related effects occur for distant point-like emitters, where retardation modifies the collective decay and the entanglement \cite{GonzalezBallesteroNJP2013,ZhengBarangerPRL2013,SinhaPRL2020,GonzalezGutierrezPRA2021} and the field can be trapped between them in a BIC \cite{FongLawPRA2017,CalajoPRL2019,AlvarezGironPRR2024}. Structured waveguides add a second departure from the ideal case \cite{GonzalezTudela&CiracPRA2017}. In arrays of coupled cavities the group velocity depends on frequency and the band has edges, outside of which atoms and photons form bound states \cite{JohnWangPRL1990,CalajoPRA2016,SanchezBurilloPRA2017,SundaresanPRX2019,PainterPRX2021,ScigliuzzoPRX2022}. Giant atoms in such environments have been studied in one and two dimensions \cite{GonzalezTudelaPRL2019,ZhaoWangPRA2020,WangKockumNoriPRL2021,Leonforte_2025,SoroPRR2024,paper} and are within current experimental reach \cite{JouannyNatPhys2026}.

Several works have addressed the problem of two giant atoms beyond the Markov approximation. For a linear waveguide, the retarded dynamics has been solved for separate and braided atoms \cite{YinPRA2022,QiuSCPMA2023,QiuPRR2024}, and the conditions under which two atoms support exact dark states are known \cite{LuPRA2026}. Reference~\cite{LuPRA2026} also points out that the states at the DFI point are only quasi-dark, because the residual time delay introduces dissipative corrections. For two waveguides coupled at several points to a photonic lattice, the exchange was found to be carried by two quasi-BICs and weakly damped by retardation \cite{LonghiOL2021}. For a cavity array waveguide, Ref.~\cite{SoroKockumPRA2023} identified the DFI with a pair of complex poles whose small imaginary parts damp the exchange, and showed numerically that the interaction degrades with the separation between coupling points and with the detuning from the band center, which also limits the fidelity of two-qubit gates \cite{RieckPRA2026}. For braided atoms at the band center, this exchange can be associated with two BICs \cite{YuPRA2025}, and bound states outside the band  together with their threshold couplings were obtained in \cite{JiaOE2024}. For two separate giant atoms in a cavity array, the exact dynamics shows lossless oscillations carried by bound states inside and outside the band \cite{WuPRA2026}, a mechanism also found for two point-like emitters \cite{TerradasMulti2026}.

These works establish that retardation modifies the DFI. In this context, it is natural to look for a simple quantitative description of the modified interaction, including analytical expressions for its decay rate and for the reduction of its strength, a master equation that replaces the Markov one, and a condition on the atomic frequency under which the decay vanishes in a structured waveguide. Such a description becomes more relevant as the number of atoms grows, because protected interactions between many atoms require more coupling points and therefore longer travel times \cite{KockumPRL2018}.

In this work we develop such a description from the exact solution of the single-excitation dynamics of any number of giant atoms in a cavity-array waveguide, based on a generalization of the formalism presented by Berman and Ford in \cite{BERMAN2010175}, and that extends the solution for a single giant atom presented in~\cite{paper}. The solution gives the exact propagator and the exact time-local master equation of the atoms. For the braided pair we find that the interaction is carried by two quasi-bound collective states. The exchange coupling itself shifts these states away from the frequency at which they are dark, and each then decays at its spectral density evaluated at its own frequency, multiplied by its weight on the atoms. This gives in closed form the decay rate, which grows quadratically with the travel time, the reduced exchange coupling, and the damped exchange between the atoms.

The same picture shows how the decay can be avoided. When the atoms are detuned from the dark frequency by the strength of the exchange coupling, one collective state becomes an exact BIC. This condition is the counterpart, for a structured waveguide, of the dark-state condition reported in~\cite{LuPRA2026}, and we show that the decay grows only quadratically with the error in the tuning. The band edges allow bound states that have no analog in a linear waveguide. A collective state of opposite parity can be bound outside the band, and together with the BIC it sustains an exchange between the atoms that does not decay. We determine the region of detuning and coupling where this occurs. For larger arrays we obtain the decay rates of the collective states of three and four atoms, and we show that three braided atoms support two degenerate BICs at a single detuning.

The paper is organized as follows. Section~\ref{sec:model} presents the model and its exact solution and propagator. Section~\ref{sec:me} shows the exact master equation and its Markovian limit. Section~\ref{sec:two} analyzes the collective states of two atoms and the fate of the DFI. Section~\ref{sec:apps} uses the bound states as decoherence-free resources, and Sec.~\ref{sec:concl} discusses the implementation and concludes.

\section{Model and exact solution}
\label{sec:model}

\begin{figure*}[t]
\centering\includegraphics[width=\textwidth,height=0.2\textheight,keepaspectratio]{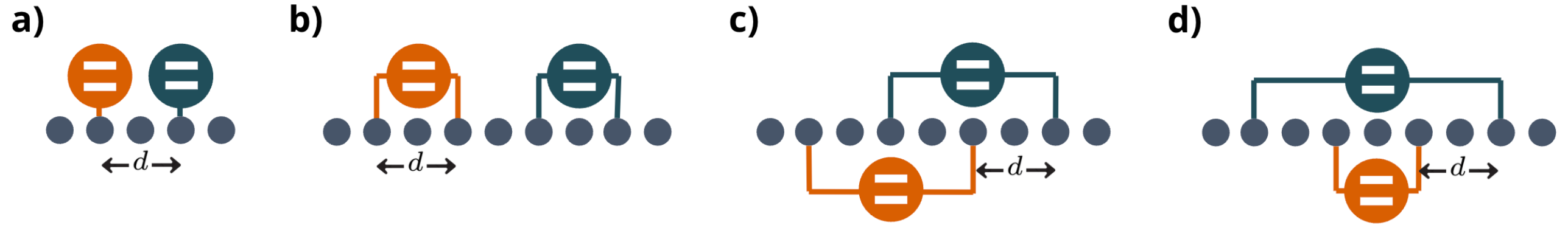}
\caption{Schematic of the arrangements of two atoms, atom 1 (orange) and atom 2 (dark), coupled to a cavity array (gray circles). (a) Two point-like atoms, each coupled to a single cavity, at a distance $d$. (b)--(d) Two giant atoms, each coupled at two points, in the (b) separate, (c) braided and (d) nested arrangements; the four coupling points lie on the sites $0,d,2d,3d$, so that $d$ is the distance between neighboring coupling points. The decoherence-free interaction occurs in the braided arrangement (c).}
\label{fig:topo}
\end{figure*}

We consider $N$ two-level atoms of frequency $\delta$. Every atom $j$ is coupled to $N_c$ cavities at the integer sites $x_{jp}$, with $p=1,\dots,N_c$, of a cavity array with on-site frequency $\omega_0$ and hopping $\xi$, see Fig.~\ref{fig:topo}. The total Hamiltonian is
\begin{align}
H={}&\delta\sum_j\sg_j^+\sg_j^-+\omega_0\sum_na_n^\dagger a_n+\xi\sum_n\big(a_{n+1}^\dagger a_n+\Hc\big)\nonumber\\
&+\frac{g_0}{N_c}\sum_j\sum_p\big(\sg_j^+a_{x_{jp}}+\Hc\big).
\label{eq:H}
\end{align}
Diagonalizing the cavity array in a rotating frame at $\omega_0$ results in the frequency band $\omega_k=2\xi\cos k$ with $\Delta=\delta-\omega_0$ measuring the detuning from the band center. In the single-excitation sector the state of the system is $\sum_j\alpha_j\ket{e_j,0}+\sum_k\beta_k\ket{G,1_k}$, where $\ket{e_j}$ has only atom $j$ excited and $\ket G$ has all atoms in the ground state. Eliminating the field amplitudes $\beta_k$ gives
\begin{equation}
\dot\alpha_j=-i\Delta\alpha_j-\sum_l\int_0^tdt'\,C_{jl}(t')\,\alpha_l(t-t'),
\label{eq:integro}
\end{equation}
with the memory kernel
\begin{equation}
C_{jl}(t)=\frac{g_0^2}{N_c^2}\sum_{p,q=1}^{N_c}(-i)^{\nu}\mathcal J_{\nu}(2\xi t),\qquad \nu=|x_{jp}-x_{lq}|,
\label{eq:kernel}
\end{equation}
where $\mathcal J_\nu$ is a Bessel function of the first kind. The kernel has one term per pair of coupling points, each negligible until $2\xi t\simeq\nu$, that is, until the travel time between the two points at the maximal group velocity. The Laplace transform of the amplitudes is $\bm\alpha(s)=[(s+i\Delta)\openone+\bb G(s)]^{-1}\bm\alpha(0)$, and the self-energy matrix can be evaluated in closed form (Appendix~\ref{app:G}),
\begin{equation}
G_{jl}(s)=\frac{G(s)}{N_c^2}\sum_{p,q=1}^{N_c}\varrho(s)^{|x_{jp}-x_{lq}|},
\label{eq:G}
\end{equation}
with $G(s)=g_0^2/\sqrt{s^2+4\xi^2}$ and $\varrho(s)=[\sqrt{s^2+4\xi^2}-s]/2i\xi$ for $\Re s>0$. Every arrangement of coupling points is thus described by a polynomial in a single function, with one term per pair of coupling points. Equation~\eqref{eq:G} contains the single giant atom of Ref.~\cite{paper} and the two-atom self-energies of Ref.~\cite{SoroKockumPRA2023} as special cases. The coupling points of an atom can also have unequal strengths $g_{jp}$. In that case, the factor $g_0^2/N_c^2$ is replaced by $g_{jp}g_{lq}$ inside the sum, and $g_0=\sum_pg_{jp}$ denotes the total coupling of the atom. For equal or unequal strengths, $g_0$ is thus the coupling of a point emitter, that is, of an atom with all its coupling points on the same cavity.

The self-energy has a branch cut along the band \cite{BERMAN2010175}, $s=-i\omega$ with $|\omega|<2\xi$. On its physical side it defines the following two real matrices,
\begin{equation}
\bb G(0^+-i\omega)=\frac{\bb J(\omega)}{2}+i\,\bb K(\omega),
\label{eq:JK}
\end{equation}
with
\begin{align}
J_{jl}(\omega)&=\frac{J(\omega)}{N_c^2}\sum_{pq}\cos[k(x_{jp}-x_{lq})],\nonumber\\
K_{jl}(\omega)&=-\frac{J(\omega)}{2N_c^2}\sum_{pq}\sin\big(k|x_{jp}-x_{lq}|\big),
\label{eq:JKjl}
\end{align}
where $J(\omega)=2g_0^2/\sqrt{4\xi^2-\omega^2}$ and $k(\omega)=\arccos(\omega/2\xi)$. The matrix $\bb J(\omega)$ contains the rates at which the atoms would radiate at the frequency $\omega$, and $\bb K(\omega)$ the corresponding frequency shifts and exchange couplings.

Following the formalism developed by Berman and Ford \cite{BERMAN2010175}, already applied to a single giant atom in Ref. \cite{paper}, we 
invert the Laplace transform along a contour that wraps the branch cut \cite{BERMAN2010175,paper}, and obtain the exact propagator of the problem, $\bm\alpha(t)=\bb U(t)\bm\alpha(0)$, as
\begin{equation}
\bb U(t)=\int_{-2\xi}^{2\xi}\frac{d\omega}{2\pi}\,e^{-i\omega t}\,\bb M_-^{-1}\,\bb J\,\bb M_+^{-1}+\sum_b\bb R_b\,e^{-i\omega_bt},
\label{eq:U}
\end{equation}
where $\bb M_\pm(\omega)=(\omega-\Delta)\openone-\bb K(\omega)\pm i\bb J(\omega)/2$. 
We emphasize the relatively simple form of the propagator, from which the dynamics of giant and point-like atoms in arbitrary configurations can be obtained. In this paper we take advantage of this solution to extract useful dynamical information that may be exploited for applications. 
The integral is the contribution of the scattering states and decays. The sum runs over the bound states, the real frequencies $\omega_b$ at which $\bb M_+$ has a null vector $\bb v_b$; outside the band $\bb J=0$ and $\bb K(\omega)=\mathrm{Im}\,\bb G(-i\omega)$ (Appendix~\ref{app:G}). They lie outside the band, where a photon is bound to the coupling points, or inside it, as bound states in the continuum (BIC). Their residues are (Appendix~\ref{app:res})
\begin{equation}
\bb R_b=\frac{\bb v_b\bb v_b^T}{\bb v_b^T\big[\openone+\bb G'(-i\omega_b)\big]\bb v_b},
\label{eq:R}
\end{equation}
and $r_b=\mathrm{Tr}\,\bb R_b$ is the weight of the bound state on the atoms, the remainder $1-r_b$ being carried by the photon. 
The integral in Eq.~\eqref{eq:U} can contain states that decay slowly. They correspond to zeros of $\det\bb M_+$ at complex frequencies $\omega-i\Gamma/2$, reached by continuing $\bb J$ and $\bb K$ through the branch cut. We call such states quasi-bound if $\Gamma\ll J(\omega)$.

\section{Exact master equation and its Markovian limit}
\label{sec:me}
The propagator $\bb U(t)$ determines the exact reduced dynamics of the atoms. Since $\bm\alpha(t)=\bb U(t)\bm\alpha(0)$, the amplitudes obey a time-local equation $\dot{\bm\alpha}=-i\bb W(t)\bm\alpha$, in which the memory of Eq.~\eqref{eq:integro} is absorbed into the time dependence of the following generator~\cite{IdeVega2017}
\begin{equation}
\bb W(t)\equiv i\,\dot{\bb U}(t)\,\bb U^{-1}(t)=\Delta\openone+\bb K(t)-i\frac{\bm\Gamma(t)}{2},
\label{eq:W}
\end{equation}
where $\bb K(t)$ and $\bm\Gamma(t)$ are Hermitian, so that $\bm\Gamma=i(\bb W-\bb W^\dagger)$ and $\bb K=(\bb W+\bb W^\dagger)/2-\Delta\openone$. For an initial state $\alpha_G\ket G+\sum_j\alpha_j(0)\ket{e_j}$ with the field in the vacuum, the density matrix of the atoms obeys (Appendix~\ref{app:me})
\begin{align}
\dot\rho={}&-i\Big[\sum_{jl}\big(\Delta\delta_{jl}+K_{jl}(t)\big)\sg_j^+\sg_l^-,\rho\Big]\nonumber\\
&+\sum_{jl}\Gamma_{jl}(t)\Big(\sg_l^-\rho\,\sg_j^+-\tfrac12\{\sg_j^+\sg_l^-,\rho\}\Big).
\label{eq:exactME}
\end{align}
This master equation is exact. The diagonal terms $K_{jj}(t)$ and $\Gamma_{jj}(t)$ are the frequency shift and the decay rate of atom $j$. The off-diagonal terms $K_{jl}(t)$ and $\Gamma_{jl}(t)$ are the exchange coupling and the collective decay rate of atoms $j$ and $l$. Note that these rates can be negative \cite{AnderssonPRA2014,BreuerBook2007}.
The Markovian limit of the exact master equation follows from Eq.~\eqref{eq:integro} in two steps (Appendix~\ref{app:me}). First, the amplitudes at earlier times in the memory integral are replaced by the present ones with the phase of the free evolution, $\bm\alpha(t-t')\to e^{i\Delta t'}\bm\alpha(t)$, which gives the generator to second order in the coupling,
\begin{equation}
\frac{\Gamma_{jl}(t)}{2}+iK_{jl}(t)=\int_0^tdt'\,e^{i\Delta t'}C_{jl}(t').
\label{eq:TCL2}
\end{equation}
Each term of the kernel in Eq.~\eqref{eq:kernel} contributes only after the travel time of a photon between its two coupling points, meaning that a giant atom builds up its decay rate in steps, and the collective rates vanish until the atoms have exchanged a photon. Second, at times longer than all these travel or delay times, the upper limit is taken to infinity, and the integral becomes the self-energy of Eq.~\eqref{eq:G} at $s=0^+-i\Delta$,
\begin{equation}
\frac{\Gamma_{jl}}{2}+iK_{jl}=G_{jl}(0^+-i\Delta)=\frac{J(\Delta)}{2N_c^2}\sum_{pq}e^{-ik_\Delta|x_{jp}-x_{lq}|},
\label{eq:markov}
\end{equation}
with $k_\Delta=k(\Delta)$. By Eq.~\eqref{eq:JK}, the Markov rates and couplings are the constant matrices $\bm\Gamma=\bb J(\Delta)$ and $\bb K=\bb K(\Delta)$. Equation~\eqref{eq:exactME} with these constant matrices coincides with the Markovian master equation of giant atoms employed in \cite{KockumPRL2018}. $J(\Delta)$ is the Markov decay rate of a point emitter with coupling $g_0$. For two point-like atoms ($N_c=1$) at a distance $d$, Eq.~\eqref{eq:markov} gives $\Gamma_{jj}=J(\Delta)$, $K_{jj}=0$, $\Gamma_{12}=J(\Delta)\cos(k_\Delta d)$ and $K_{12}=-J(\Delta)\sin(k_\Delta d)/2$, which recovers the Markovian limit of two distant qubits \cite{DiazCamachoPRA2015} (the sign of $K_{12}$ depends on that of the hopping). Both steps assume that the atoms evolve slowly, at rates of order $J(\Delta)$, on the scale of the travel times.

The exact coefficients differ from these constants in two ways. They build up only at the travel times, as described above, and the values that they reach afterwards are determined by the frequencies at which the collective states actually evolve, not by the atomic frequency $\Delta$ itself. Section~\ref{sec:meb} gives these values for the braided pair.

\begin{figure*}[t]
\centering\includegraphics[width=\textwidth]{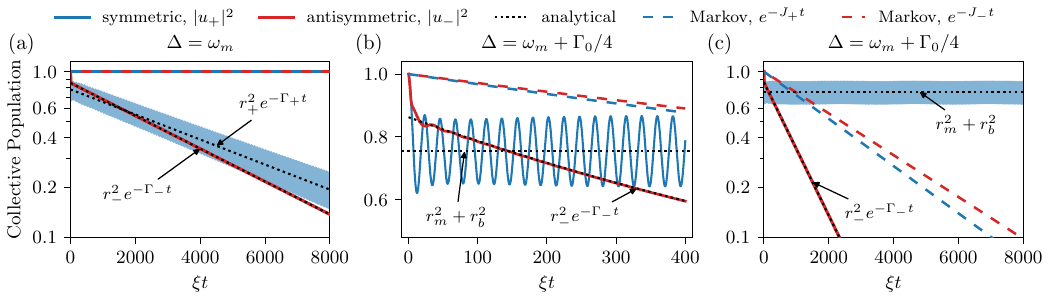}
\caption{Populations of the two collective states, $|u_\pm|^2$, of two braided atoms with $d=3$ and $g_0=\xi/5$, each from an exact lattice simulation started in that state. (a) DFI point, $\Delta=\omega_m$: both states decay as $r_\pm^2e^{-\Gamma_\pm t}$ with the weights and rates of Eq.~\eqref{eq:SC}, without adjustable parameter (dotted black lines). (b) Detuning of Eq.~\eqref{eq:Dstar}, $\Delta=\omega_m+\Gamma_0/4$, at short times and on a linear scale: the symmetric state is an exact bound state in the continuum and beats, without decaying, with the bound state of the same sector above the band, around the level $r_m^2+r_b^2$ (dotted), where $r_m$ and $r_b$ are the residues of these two states. (c) Same detuning at long times, with the axes of (a): the beat of the symmetric state appears as a band, as in (a), and the antisymmetric state decays four times faster than in (a) (dotted: Eq.~\eqref{eq:SC}). Dashed lines indicate the Markov approximation, $e^{-J_\pm(\Delta)t}$.}
\label{fig:dfi}
\end{figure*}

\section{Collective states and decoherence-free interactions}
In this section we use the exact propagator of Eq.~\eqref{eq:U} to go beyond the Markov description of the DFI \cite{KockumPRL2018,CarolloPRR2020,CilluffoPRR2020,KockumPRA2022}, and to determine what sets the damping found numerically in Ref.~\cite{SoroKockumPRA2023}, how it scales, and under which conditions it vanishes.
\label{sec:two}
\subsection{Symmetric and antisymmetric sectors}

We take two identical giant atoms with two coupling points each on the sites $0,d,2d,3d$ (Fig.~\ref{fig:topo}). Their self-energies in the separate, braided and nested arrangements were obtained in Ref.~\cite{SoroKockumPRA2023} and follow from Eq.~\eqref{eq:G} by counting the pairs of coupling points at each separation. In the separate pair (atom 1 at $0$ and $d$, atom 2 at $2d$ and $3d$) and in the braided pair (atom 1 at $0$ and $2d$, atom 2 at $d$ and $3d$) the two atoms are related by a shift, so the problem separates into the symmetric and antisymmetric collective states $\ket\pm=(\ket{e_1}\pm\ket{e_2})/\sqrt2$, with amplitudes $u_\pm=(\alpha_1\pm\alpha_2)/\sqrt2$ and self-energies $G_\pm=G_{11}\pm G_{12}$. With $r\equiv\varrho(s)^d$ the sector self-energies factorize,
\begin{align}
G_+^{\rm sep}=G_+^{\rm br}&=\tfrac14G\,(1+r)(r^2+r+2),\nonumber\\
G_-^{\rm sep}&=\tfrac14G\,(1+r)(1-r)(2+r),\nonumber\\
G_-^{\rm br}&=\tfrac14G\,(1-r)(r^2-r+2).
\label{eq:Gsec}
\end{align}
The symmetric sectors coincide. The symmetric state couples to the four points with equal weights whichever atom owns each point. The difference between separate and braided atoms resides in the antisymmetric sector, where the signs of the four coupling points are $(+,+,-,-)$ for separate and $(+,-,+,-)$ for braided atoms.

On the cut, with $\phi=k(\omega)d$ the phase between neighboring coupling points and $c=\cos\phi$, the sector spectral densities $J_\pm=J_{11}\pm J_{12}$ are
\begin{align}
J_+^{\rm sep}=J_+^{\rm br}&=J(\omega)\,c^2(1+c),\nonumber\\
J_-^{\rm sep}&=J(\omega)\,(1+c)^2(1-c),\nonumber\\
J_-^{\rm br}&=J(\omega)\,c^2(1-c).
\label{eq:Jsec}
\end{align}
At the dark frequencies $\omega_m=2\xi\cos[(2m+1)\pi/2d]$, $m=0,\dots,d-1$, where $\phi=(2m+1)\pi/2$, both spectral densities of the braided pair vanish, with a double zero, whereas only the symmetric one of the separate pair does. For the braided pair, to which we now turn, the sector shifts $K_\pm=K_{11}\pm K_{12}$ are
\begin{equation}
K_\pm(\omega)=-\tfrac18J(\omega)\big[2\sin2\phi\pm(3\sin\phi+\sin3\phi)\big],
\label{eq:sectors}
\end{equation}
so that $K_\pm(\omega_m)=\mp(-1)^m\Gamma_0/4$, where $\Gamma_0\equiv J(\omega_m)$ is the Markov decay rate of a point emitter with coupling $g_0$ at the dark frequency. We take $m=0$, the dark frequency closest to the upper band edge, unless stated otherwise. For atoms tuned to it, $\Delta=\omega_m$, the Markov rates $J_\pm(\Delta)$ vanish and the Markov frequencies are $\omega_m\mp\Gamma_0/4$. These are two collective states that do not decay and are split by $\Gamma_0/2$, which we recognize as the DFI. We therefore call $\Delta=\omega_m$ the DFI point.

\subsection{Quasi-bound states at the decoherence-free point}
\label{sec:dfi}

The Markov prediction overlooks that a state radiates at the frequency at which it oscillates, and that the shift has moved the two collective states away from $\omega_m$. For one sector, the zero of $\bb M_+$ is the solution of $\omega-\Delta-K_\pm(\omega)+iJ_\pm(\omega)/2=0$. When $J_\pm$ is small its real part fixes the frequency of the state and its imaginary part the decay rate (Appendix~\ref{app:rate}),
\begin{align}
\Gamma_\pm&\simeq r_\pm\,J_\pm(\omega_\pm),\nonumber\\
\omega_\pm&=\Delta+K_\pm(\omega_\pm),\qquad r_\pm=\frac{1}{1-K_\pm'(\omega_\pm)}.
\label{eq:SC}
\end{align}
The state decays at its spectral density evaluated at its own, self-consistent frequency, multiplied by the residue $r_\pm$, its weight on the atoms. For two point-like atoms, a similar expression without the residue was obtained in Ref.~\cite{FacchiPRA2016}. With the explicit functions of Eqs.~\eqref{eq:Jsec} and \eqref{eq:sectors}, Eq.~\eqref{eq:SC} requires only the root of one real equation.
Equation~\eqref{eq:SC} simplifies when the travel time between neighboring coupling points, $\tau=d/v_g$ with $v_g$ the group velocity at $\omega_m$, is short compared with the atomic lifetime. A photon detuned by $\omega-\omega_m$ acquires an additional phase $\tau(\omega-\omega_m)$ between two coupling points, so that $c\simeq\tau(\omega-\omega_m)$ and $J_\pm\simeq\Gamma_0[\tau(\omega-\omega_m)]^2$ near the dark frequency. To lowest order the states sit at their Markov frequencies, $\omega_\pm\simeq\omega_m\mp\Gamma_0/4$, and
\begin{equation}
\Gamma_\pm\simeq\Gamma_0\left(\frac{\tau\Gamma_0}{4}\right)^2,\qquad\tau\Gamma_0\ll1.
\label{eq:law}
\end{equation}
The DFI is decoherence free only to the extent that retardation is negligible, in line with the quasi-dark character of these states pointed out in Ref.~\cite{LuPRA2026} for a linear waveguide.

A simple approach that goes beyond this limit is to keep the weights of the two states. Expanding Eq.~\eqref{eq:sectors} to first order about $\omega_m$ gives the weights $r_\pm\simeq(1+\tau\Gamma_0/2\pm\beta\Gamma_0/4)^{-1}$, with $\beta=J'(\omega_m)/\Gamma_0=\omega_m/(4\xi^2-\omega_m^2)$, and therefore
\begin{equation}
\omega_\pm\simeq\omega_m\mp r_\pm\frac{\Gamma_0}{4},\qquad\Gamma_\pm\simeq r_\pm^3\,\Gamma_0\left(\frac{\tau\Gamma_0}{4}\right)^2 .
\label{eq:next}
\end{equation}
Retardation thus enters through the residues $r_\pm$, and now it distinguishes the two states through the slope of the spectral density via $\beta$. For $d=1$ at the band center, where $\beta=0$, Eq.~\eqref{eq:next} coincides with the resonance shifts and linewidths obtained in Ref.~\cite{YangCharging2026}.

\begin{figure*}[t]
\centering\includegraphics[width=\textwidth]{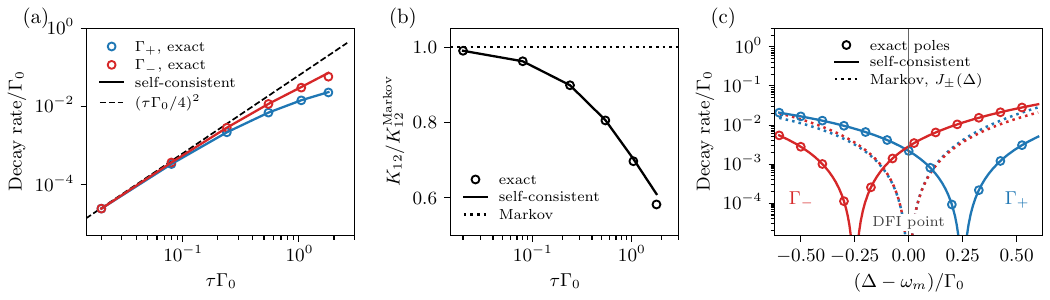}
\caption{Decay rates and exchange coupling of the collective states of the braided pair. In all panels symbols are exact poles, solid lines Eq.~\eqref{eq:SC} and dotted lines the Markov approximation. (a) Decay rates of the symmetric (blue) and antisymmetric (red) states at the DFI point, $\Delta=\omega_m$, as functions of $\tau\Gamma_0$, for $g_0=\xi/5$ and $d=1,\dots,6$. Dashed line: Eq.~\eqref{eq:law}. The Markov rates are zero. (b) Exchange coupling $K_{12}$ of Eq.~\eqref{eq:corrME} in units of its Markov value $-\Gamma_0/4$, for the same parameters. (c) Decay rates as functions of the detuning, for $d=3$ and $g_0=\xi/5$. The Markov rates $J_\pm(\Delta)$ vanish together at $\Delta=\omega_m$; each exact rate vanishes at its bound-state condition, Eq.~\eqref{eq:Dstar}.}
\label{fig:rates}
\end{figure*}

Figures~\ref{fig:dfi}(a) and \ref{fig:rates}(a) compare these predictions with the exact decay rates, which the Markov approximation sets to zero for every $\tau\Gamma_0$. The exact rates are obtained from the complex zeros of the pole equation and, independently, from lattice simulations of Eq.~\eqref{eq:H}. 
In the example of Fig.~\ref{fig:dfi}(a), Eq.~\eqref{eq:SC} reproduces the exact rates of the two states, and gives the weights $r_\pm^2$ at which the states are populated. It also reproduces the frequency and the damping of the oscillations reported in Ref.~\cite{LonghiOL2021} for two waveguides with three coupling points each. Equation~\eqref{eq:law} gives the scaling for $\tau\Gamma_0\ll1$ but overestimates the decay as $\tau\Gamma_0$ grows. Equation~\eqref{eq:next} corrects this deviation and stays within about ten percent of the exact rates up to $\tau\Gamma_0\approx1$.

Equation~\eqref{eq:SC} remains accurate as long as the decay rate is small compared with the distance of the state to the band edge. The shift moves the symmetric state away from the edge, and its estimate stays very close to the exact rate over the whole range of Fig.~\ref{fig:rates}(a). The antisymmetric state is pushed toward the edge. At the largest $\tau\Gamma_0$ shown its estimate is above the exact value, and its decay starts to deviate from a single exponential (Appendix~\ref{app:num}). For $\tau\Gamma_0>8\xi/(2\xi+\omega_m)\simeq2$, which is Eq.~\eqref{eq:dc} at the DFI point, the antisymmetric sector acquires a bound state above the band (Sec.~\ref{sec:boc}) and its decay is no longer described by a single rate. This regime is the subject of Sec.~\ref{sec:apps}.

\subsection{Damped exchange between the atoms}
\label{sec:meb}

The frequencies and decay rates given by Eq.~\eqref{eq:SC} also determine the coefficients that the exact master equation of Sec.~\ref{sec:me} reaches at long times. The two atoms are related by a shift, so that $\Gamma_{22}=\Gamma_{11}$ and $K_{22}=K_{11}$, and each collective state evolves independently, $u_\pm(t)=U_\pm(t)u_\pm(0)$ with $U_\pm=U_{11}\pm U_{12}$. Equation~\eqref{eq:W} then reads
\begin{equation}
i\,\frac{\dot U_\pm}{U_\pm}=\Delta+K_{11}\pm K_{12}-i\frac{\Gamma_{11}\pm\Gamma_{12}}{2},
\label{eq:Gpm}
\end{equation}
so that $\Gamma_{11}(t)\pm\Gamma_{12}(t)=-d\ln|U_\pm(t)|^2/dt$ are the decay rates of the two collective states at each time. Once the quasi-bound poles dominate, $U_\pm(t)\simeq r_\pm e^{-i\omega_\pm t-\Gamma_\pm t/2}$, the left-hand side is $\omega_\pm-i\Gamma_\pm/2$, and Eq.~\eqref{eq:exactME} has the constant coefficients
\begin{align}
\Gamma_{11}=\Gamma_{22}&=\frac{\Gamma_++\Gamma_-}{2},\qquad\Gamma_{12}=\frac{\Gamma_+-\Gamma_-}{2},\nonumber\\
K_{12}&=\frac{\omega_+-\omega_-}{2},
\label{eq:corrME}
\end{align}
and the common shift $K_{11}=K_{22}=(\omega_++\omega_-)/2-\Delta$, in place of the Markov values $\Gamma_{jl}=0$ and $K_{12}=-\Gamma_0/4$. With these coefficients, Eq.~\eqref{eq:exactME} is the master equation of the DFI beyond the Markov approximation. It keeps the Lindblad form, with a weaker exchange coupling and a small collective decay, and it holds after a transient in which the populations of the collective states drop to $r_\pm^2$. For atom 1 initially excited, the populations of the two atoms are then
\begin{align}
|\alpha_{1,2}(t)|^2\simeq\tfrac14\big[&r_+^2e^{-\Gamma_+t}+r_-^2e^{-\Gamma_-t}\nonumber\\
&\pm2r_+r_-e^{-(\Gamma_++\Gamma_-)t/2}\cos(\omega_+-\omega_-)t\big],
\label{eq:pops}
\end{align}
with an exchange interaction at the frequency $|\omega_+-\omega_-|=2|K_{12}|$, which is the splitting between the two collective states, damped by the mean of the two rates. This is the damped exchange found numerically in Ref.~\cite{SoroKockumPRA2023}, and described with two resonance poles in Ref.~\cite{YangCharging2026} for $d=1$ at the band center. Equation~\eqref{eq:pops}, with the weights and rates of Eq.~\eqref{eq:SC}, follows the exact populations once the transient is over. Figure~\ref{fig:rates}(b) shows $K_{12}$ in units of its Markov value. It is clear that retardation weakens the exchange. Equation~\eqref{eq:next} gives this reduction in closed form, $K_{12}\simeq-(r_++r_-)\Gamma_0/8$, which is the Markov value multiplied by the mean weight of the two states, close to the factor $(1+\tau\Gamma_0/2)^{-1}$. Retardation also limits the range of the interaction between point-like emitters \cite{SinhaPRA2020}. The coefficients of Eq.~\eqref{eq:corrME} assume a single pole in each sector. This is the case in the antisymmetric sector, where the time-averaged coefficients of the lattice simulation of Fig.~\ref{fig:dfi}(a) agree with them (Appendix~\ref{app:num}). The symmetric sector also holds a bound state above the band (Sec.~\ref{sec:boc}). Its interference with the quasi-bound state makes the instantaneous decay rate oscillate at their frequency difference and change sign, so that Eq.~\eqref{eq:corrME} describes the symmetric state on average over this beat.

\subsection{Exact bound states in the continuum}
\label{sec:bic}

Equation~\eqref{eq:SC} also shows how to remove the decay of one state. The rate vanishes when the state itself, rather than the bare atom frequency, sits at the dark frequency. Since $J_\pm(\omega_m)=0$, the pole equation has the real solution $\omega=\omega_m$ if and only if
\begin{equation}
\Delta=\omega_m-K_\pm(\omega_m)=\omega_m\pm\frac{\Gamma_0}{4},
\label{eq:Dstar}
\end{equation}
i.e., when the atomic frequency is offset by minus the shift of the collective state, which is then an exact BIC. For $N$ atoms the condition reads $\bb J(\omega_m)\bb v=0$ and $\bb K(\omega_m)\bb v=(\omega_m-\Delta)\bb v$. The collective state $\bb v$ must not radiate at $\omega_m$, it must be an eigenvector of $\bb K(\omega_m)$, and the detuning must compensate the corresponding shift. For two separate giant atoms in a cavity array the same condition was derived in~\cite{WuPRA2026}. It is also given in~\cite{YangCharging2026}, and its counterpart for a linear waveguide is the dark-state condition of~\cite{LuPRA2026}.

This condition need not be met exactly. If the detuning misses the exact frequency by $\varepsilon$, the state sits at $\omega_m+r_m\varepsilon$, with $r_m$ the residue of the bound state, and Eq.~\eqref{eq:SC} gives $\Gamma_\pm\simeq r_m^3\,\Gamma_0\,(\tau\varepsilon)^2$, quadratic in the error, as was found for two point-like atoms when their distance is varied \cite{FacchiPRA2016}. At the DFI point the error is the shift itself, $\varepsilon=\mp\Gamma_0/4$, which gives Eq.~\eqref{eq:next}. Figure~\ref{fig:rates}(c) shows the decay rates of the two collective states as functions of the detuning, together with the Markov rates $J_\pm(\Delta)$. In the Markov approximation both rates vanish at the same detuning, $\Delta=\omega_m$. The exact rates vanish at two different detunings, displaced from $\omega_m$ by the shifts of the two states, and Eq.~\eqref{eq:SC} follows them throughout. Where a state is exactly bound, the Markov approximation predicts that it decays; at $\Delta=\omega_m$, where it predicts no decay, neither state is bound. The DFI point lies midway between the two BIC conditions of Eq.~\eqref{eq:Dstar}.

Figures~\ref{fig:dfi}(b) and \ref{fig:dfi}(c) show the case $\Delta=\omega_m+\Gamma_0/4$. The symmetric state no longer decays; its population beats with a bound state of the same sector above the band, as an oscillating bound state of the two atoms \cite{KockumPRR2020,Leong-Chuang2023,paper}. The Markov approximation instead predicts that both states decay at this detuning (dashed lines). The two conditions of Eq.~\eqref{eq:Dstar} cannot be met simultaneously, and the antisymmetric state, now further from the dark frequency, decays four times faster than at the DFI point. For the atoms this means that the exchange fades while the part of the excitation carried by the bound states remains shared between them. An undamped exchange needs a bound state in each sector.

\subsection{Bound states outside the continuum}
\label{sec:boc}

\begin{figure*}[t]
\centering
\includegraphics[width=\textwidth]{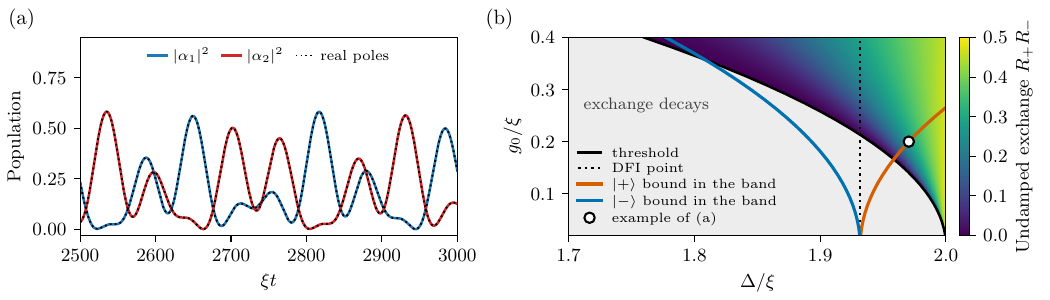}
\caption{Undamped exchange between two braided atoms with $d=6$. (a) Exact lattice simulation for $g_0=\xi/5$ at the detuning of Eq.~\eqref{eq:Dstar}, $\Delta=\omega_m+\Gamma_0/4$, with atom 1 initially excited: populations of the two atoms at long times (solid) and the three real poles of Eq.~\eqref{eq:beat} (dotted). (b) Amplitude $R_+R_-$ of the oscillation of the atomic populations that survives at long times, from the bound states outside the band, in the plane of detuning and coupling (color scale); in the gray region the antisymmetric sector has no bound state and the exchange decays. Black line: threshold of Eq.~\eqref{eq:dc}. Dotted line: DFI point, $\Delta=\omega_m$. Colored lines: detunings of Eq.~\eqref{eq:Dstar}, at which the symmetric (orange) or the antisymmetric (blue) state is bound inside the band and adds its weight. Circle: parameters of (a).}
\label{fig:exchange}
\end{figure*}

The states considered so far lie inside the band. The atoms can also bind a photon at a frequency outside it, in a state that does not decay, and the factorized form of Eq.~\eqref{eq:Gsec} gives the condition for such a state to exist. Above the band $\varrho\to e^{-\kappa}$ with $\cosh\kappa=\omega/2\xi$, and the pole equation of a sector reads $\omega-\Delta=g_0^2\,\lambda_\pm(e^{-\kappa d})/\sqrt{\omega^2-4\xi^2}$, where $\lambda_\pm=G_\pm/G$ are the polynomials of Eq.~\eqref{eq:Gsec}. At the band edge $\lambda_+\to2$ and the right-hand side diverges, so the symmetric state always binds a photon, as a single giant atom does. The antisymmetric polynomials vanish there, $\lambda_-^{\rm sep}\simeq\tfrac32\kappa d$ and $\lambda_-^{\rm br}\simeq\tfrac12\kappa d$, and the right-hand side stays finite. For atoms tuned inside the band, the antisymmetric sector therefore has a bound state above the band only beyond a critical separation,
\begin{equation}
d_c^{\rm sep}=\frac{4\xi(2\xi-\Delta)}{3g_0^2},\quad d_c^{\rm br}=3d_c^{\rm sep}=\frac{4\xi(2\xi-\Delta)}{g_0^2},
\label{eq:dc}
\end{equation}
in units of the lattice spacing. Braided atoms need a three times larger separation than separate ones, because the alternating signs of their coupling points cancel the band-edge singularity more efficiently. The exact pole equation confirms these thresholds: for $\Delta=1.9\,\xi$ and $g_0=\xi/5$, Eq.~\eqref{eq:dc} gives that the bound state first appears at $d=4$ for separate and at $d=11$ for braided atoms. Expressed as critical couplings, they agree with the thresholds given in~\cite{YangCharging2026} for both arrangements, which recover those of~\cite{JiaOE2024} for atoms at the band center. The threshold for separate atoms was also obtained in~\cite{WuPRA2026}. Reference~\cite{SoroKockumPRA2023} observed that further poles contribute to the dynamics of the braided pair as the separation and the detuning grow; Eq.~\eqref{eq:dc} is the condition for the bound state of the antisymmetric sector for this to happen. Bound states also form below the band. For atoms tuned near the upper band edge their weight on the atoms is negligible, below $10^{-4}$ for the parameters of Figs.~\ref{fig:dfi} and \ref{fig:exchange}(a), and we do not consider them further.

\section{Decoherence-free resources from bound states}
\label{sec:apps}

In Sec.~\ref{sec:two} we showed that the collective states that carry the DFI decay, unless the atomic frequency is tuned so that one of them becomes a bound state in the continuum. In this section we use the bound states of the system, inside and outside the band, to obtain what the DFI cannot provide beyond the Markov approximation. We first show that the braided pair exchanges an excitation without decay when each of its two sectors holds a bound state. We then extend the decay-rate estimate of Sec.~\ref{sec:two} to chains of atoms, and finally show that three braided atoms hold a pair of states that are decoupled from the waveguide.

\subsection{Excitation exchange without decay in the braided pair}

After the transient, only the bound states contribute to the propagator of Eq.~\eqref{eq:U}. For two identical atoms related by a shift, with atom 1 initially excited, the amplitudes then tend to
\begin{equation}
\alpha_{1,2}(t)\to\frac12\Big[\sum_{b\in+}r_b\,e^{-i\omega_bt}\pm\sum_{b\in-}r_b\,e^{-i\omega_bt}\Big].
\label{eq:beat}
\end{equation}
The atoms exchange the excitation indefinitely if each sector holds a bound state with appreciable weight. The exchange is characterized by the total weight of the bound states in each sector, $R_\pm=\sum_{b\in\pm}r_b$. The fraction of the excitation that is radiated during the transient is $1-(R_++R_-)/2$, and the population of atom 2 is bounded by $(R_++R_-)^2/4$, a value that it approaches whenever the phases of the poles align \cite{YangCharging2026}; with one bound state in each sector the populations oscillate with the amplitude $R_+R_-$.

When the atoms are tuned to $\Delta=\omega_m+\Gamma_0/4$, the condition of Eq.~\eqref{eq:Dstar} for the symmetric state, this state is a BIC. The symmetric sector then holds two bound states, the BIC and the bound state above the band, which always exists (Sec.~\ref{sec:boc}). Equation~\eqref{eq:dc}, evaluated at this detuning, determines when the antisymmetric sector holds one. The dark frequency must be close enough to the band edge. For $g_0=\xi/5$ the condition fails for $d\le5$, which is why the antisymmetric state decays in Fig.~\ref{fig:dfi}(c) and the exchange fades, and holds from $d=6$ on. The exact pole equation agrees with Eq.~\eqref{eq:dc} in all the cases we examined ($2\le d\le12$ and $0.1\le g_0/\xi\le0.3$).

Figure~\ref{fig:exchange}(a) shows the populations of the two atoms for $d=6$ and $g_0=\xi/5$. Three real poles carry the whole dynamics, and the lattice simulation coincides with Eq.~\eqref{eq:beat} at long times. As expected, the excitation keeps oscillating coherently between the atoms. In this example about $23\%$ of the excitation is radiated and the population of atom 2 reaches $0.58$. The transfer improves as the detuning of Eq.~\eqref{eq:Dstar} approaches the band edge, where the bound states outside the band start to contribute. For the same coupling above, the population of atom 2 reaches about $0.7$ at the largest separation for which this detuning still lies inside the band. The transfer can be improved with more coupling points. For example, two atoms with three coupling points of relative strengths $1{:}2{:}1$ reach a population of $0.76$, with only  $13\%$ radiated, at a detuning as far from the band edge as that of Fig.~\ref{fig:exchange}(a) (Appendix~\ref{app:num}).

Figure~\ref{fig:exchange}(b) shows, for $d=6$, the region of detuning and coupling in which the exchange is undamped; the white circle marks the example of Fig.~\ref{fig:exchange}(a). The exchange lasts indefinitely above the line of Eq.~\eqref{eq:dc}. At the DFI point this requires a strong coupling and leaves a small amplitude, whereas on the line of Eq.~\eqref{eq:Dstar} on which the symmetric state is bound, the exchange sets in at a weaker coupling and a large part of it survives.

Lasting interactions are known for atoms tuned in a band gap, where no photon propagates and the exchange is carried by overlapping bound states outside the band \cite{ShahmoonPRA2013,DouglasNatPhoton2015,SoroKockumPRA2023}. Here the atoms are tuned inside the band, where they can radiate, and one of the three bound states that carry the exchange lies in the continuum; in contrast with the DFI, the exchange does not decay. However, part of the excitation is radiated and the transfer is incomplete. Undamped oscillations of this kind were reported for separate giant atoms \cite{WuPRA2026} and point-like emitters \cite{TerradasMulti2026}; here they occur for the braided pair, which also hosts the DFI.

\begin{table}[t]
\caption{Decay rates of the collective modes at a common dark frequency, in units of $10^{-3}\Gamma_0$, for $g_0=\xi/5$: the braided pair with $d=3$, the chain of three atoms with $d=5$, and the chain of four atoms with $d=3$. The dark frequencies are $\omega_m=\sqrt3\,\xi$, $\xi$ and $\sqrt2\,\xi$, respectively. Modes are labeled by their unnormalized vectors.}
\label{tab:chain}
\begin{ruledtabular}
\begin{tabular}{lccc}
mode & Eq.~\eqref{eq:modes} & Eq.~\eqref{eq:SC} & exact \\
\colrule
$(1,1)$ & $3.60$ & $2.17$ & $2.17$ \\
$(1,-1)$ & $3.60$ & $2.85$ & $2.85$ \\
\colrule
$(1,1,1)$ & $10.0$ & $6.63$ & $6.56$ \\
$(1,0,-1)$ & $2.81$ & $1.95$ & $1.95$ \\
$(1,-2,1)$ & $0.313$ & $0.243$ & $0.233$ \\
\colrule
$(1,1,1,1)$ & $35.8$ & $20.6$ & $20.1$ \\
$(1,1,-1,-1)$ & $6.15$ & $3.70$ & $3.49$ \\
$(1,-1,-1,1)$ & $1.05$ & $0.723$ & $0.683$ \\
$(1,-1,1,-1)$ & $0.181$ & $0.159$ & $0.183$ \\
\end{tabular}
\end{ruledtabular}
\end{table}

\subsection{Giant atom networks}
\label{sec:net}

The reasoning of Sec.~\ref{sec:two} applies to any set of giant atoms with a common dark frequency, again denoted $\omega_m$. Each eigenvector $\bb v_\mu$ of $\bb K(\omega_m)$ defines a collective mode with $J_\mu=\bb v_\mu^T\bb J\bb v_\mu$ and $K_\mu=\bb v_\mu^T\bb K\bb v_\mu$, which obeys Eq.~\eqref{eq:SC} with $\pm$ replaced by $\mu$, and to leading order
\begin{equation}
\Gamma_\mu\simeq\tfrac12\,J_\mu''(\omega_m)\,K_\mu(\omega_m)^2 .
\label{eq:modes}
\end{equation}
For the pair, $J_\pm''(\omega_m)=2\Gamma_0\tau^2$ and $K_\pm(\omega_m)=\mp\Gamma_0/4$, so that Eq.~\eqref{eq:modes} reduces to Eq.~\eqref{eq:law}.
The decay rate of a mode depends on its shift from the dark frequency and on the curvature of its spectral density there. Table~\ref{tab:chain} lists the rates for chains of three and four braided atoms in which every pair has a protected interaction \cite{KockumPRL2018}. The self-consistent estimate reproduces the exact rates within six percent, except for the slowest mode of the four-atom chain, whose rate is raised by its coupling to a faster mode of the same parity, which Eq.~\eqref{eq:SC} neglects. Notice that within one chain the lifetimes of the modes might differ by up to two orders of magnitude.

\subsection{A protected pair of states of three braided atoms}

\begin{figure}[t]
\centering

\includegraphics[width=\columnwidth]{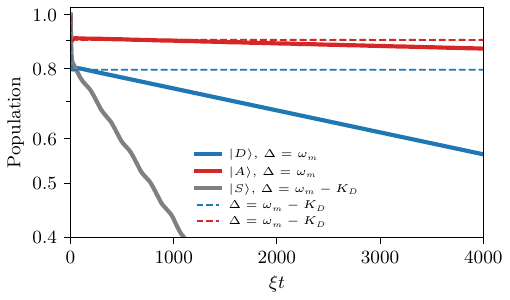}
\caption{Exact lattice simulation of three braided atoms ($d=5$, $g_0=\xi/5$): total atomic population with a collective state as the initial state. At the DFI point, $\Delta=\omega_m$ (solid), the degenerate states $\ket D$ (blue) and $\ket A$ (red) decay; at the shifted detuning $\Delta=\omega_m-K_D$ (dashed), they keep constant weights, the squares of their residues, while the third state $\ket S$ (gray, shown at the shifted detuning) decays.}
\label{fig:three}
\end{figure}
In the three-atom chain of Table~\ref{tab:chain}, two collective states can be made exact bound states at the same detuning. The coupling points of the atoms follow the pattern $abc\,abc$, so that all pairs interact without decay in the Markov approximation \cite{KockumPRL2018}.
At a frequency at which each atom is dark, again denoted $\omega_m$, $\bb J(\omega_m)=0$ and the three exchange couplings are equal, $K_{12}=K_{23}=K_{13}$, as follows from Eq.~\eqref{eq:JKjl}. Hence $\bb K(\omega_m)$ has a nondegenerate eigenvector, $\ket S\propto(1,1,1)$, and a degenerate pair, $\ket D\propto(1,0,-1)$ and $\ket A\propto(1,-2,1)$. Because the pair shares the shift $K_D$, the single detuning $\Delta=\omega_m-K_D$ satisfies the bound-state condition for both states at once. The result is a two-dimensional subspace of exact bound states in the continuum (dashed lines in Fig.~\ref{fig:three}). Any superposition of the two is stationary and decoupled from the waveguide, without approximation. The construction does not rely on fine tuning of $d$ or $g_0$, since the degeneracy holds at every such frequency. The exception is when the phase between neighboring coupling points is a multiple of $\pi$, where the exchange vanishes and $\ket S$ is bound as well. For point-like atoms at Bragg spacing, $N$ atoms hold $N-1$ degenerate bound states for any delay \cite{DincQuantum2019,GiovineLopez2026}. At the DFI point the same two states decay (solid lines in Fig.~\ref{fig:three}). The third state, $\ket S$, radiates (gray line in Fig.~\ref{fig:three}). Since the three collective states span the single-excitation space of the atoms, any process that conserves the excitation and takes the system out of the protected subspace populates $\ket S$, and the excitation is then emitted into the waveguide as a photon, which in principle signals the error \cite{KubicaPRX2023}. The pair $\{\ket D,\ket A\}$ is therefore a natural candidate for a qubit protected from decay into the waveguide, like the one proposed in decoherence-free subspaces of point-like atoms in~\cite{PaulischNJP2016}. BICs of two and three giant atoms have been proposed to prepare entangled states \cite{WengPRA2025,LegonSciRep2026}. We have not yet analyzed how to operate on such a qubit. The form of the states suggests one possible way: $\ket D$ has no weight on the middle atom, so a detuning of that atom alone leaves $\ket D$ unaffected and couples $\ket A$ to the radiating state $\ket S$, which would release $\ket A$ selectively.

\section{Discussion and conclusions}
\label{sec:concl}

The effects reported here are within experimental reach with superconducting circuits. The decoherence-free exchange between braided giant atoms has been measured on a transmission line \cite{Kannan2020}, atom-photon bound states have been observed in structured waveguides \cite{SundaresanPRX2019,ScigliuzzoPRX2022}, and a giant atom has been coupled to a cavity array \cite{JouannyNatPhys2026}, a platform that can be extended to two braided qubits. For a hopping $\xi/2\pi=250$~MHz, typical of these arrays \cite{ScigliuzzoPRX2022,JouannyNatPhys2026}, and the parameters of Fig.~\ref{fig:dfi}, the atoms exchange the excitation with a period of $0.11~\mu$s, well below the qubit coherence times of about $1~\mu$s reported in Ref.~\cite{JouannyNatPhys2026}, and a detuning of only $\Gamma_0/4\simeq2\pi\times5$~MHz turns a collective state into a BIC. At this detuning the other collective state decays at $2\pi\times0.23$~MHz, so that the contrast between the two decay rates reveals the BIC. The residual decay of the DFI increases with $\tau\Gamma_0$. For $d=5$ and $g_0=2\xi/5$ at the band center \cite{SoroKockumPRA2023} it reaches $2\pi\times0.2$~MHz, comparable to the intrinsic relaxation rate of that qubit. Since our model assumes an infinite array without losses, an experiment requires low cavity loss and impedance-matched ends, because reflections change the conditions for the DFI~\cite{LiuPRA2026}.

In summary, we have studied the decoherence-free interaction between giant atoms beyond the Markov approximation, starting from the exact solution of the single-excitation dynamics of any number of giant atoms coupled at arbitrary points of a cavity array. The solution gives the exact propagator, which contains contributions from the scattering states of the continuum and from the bound states. From it we have derived an exact time-local master equation for the atoms, which has the structure of a Lindblad equation with time-dependent rates that encode the effects of retardation. A master equation of the same form, but with constant rates, was originally used to obtain the DFI in braided giant atoms~\cite{KockumPRL2018}. Since real qubits also undergo dephasing, a standard dephasing term can be added to Eq.~\eqref{eq:exactME} to describe this process approximately.

For two braided atoms, we have shown that the exchange coupling shifts the collective states away from the dark frequency. The decay rate of each state is then given by its spectral density at the shifted frequency, multiplied by a correction factor, the residue, which does not appear in the usual Markovian description. These frequencies and rates are the long-time coefficients of the exact master equation, which describes a weaker and damped exchange, in agreement with the exact poles and with lattice simulations.

A collective state becomes an exact bound state in the continuum when the atomic frequency compensates this shift. In the braided pair this is possible for only one state at a time. Beyond the critical separation at which the antisymmetric state binds a photon outside the band, the two atoms exchange the excitation indefinitely in the region of detuning and coupling of Fig.~\ref{fig:exchange}(b), although part of the excitation is radiated and the transfer is therefore incomplete. With a similar estimate, we have computed the decay rates of the collective modes of longer chains. In three braided atoms, we found that a degenerate pair of collective states is exactly bound at a single detuning, which makes it a natural candidate for a protected qubit. Gates on this pair of states and the dynamics beyond one excitation are left for future work.

\textit{Note added.}---While completing this manuscript, we became aware of a recent work by Yang \textit{et al.}~\cite{YangCharging2026}, who study two giant atoms coupled to a cavity array as a quantum battery. Their expressions for the resonance linewidths, the BIC condition and the bound-state thresholds agree with ours where the two works overlap.

\section*{Data availability}

The code that reproduces the numerical results and figures of this work is available from the authors upon reasonable request.

\begin{acknowledgments}
This work was supported by SECIHTI--Mexico under grant No.\ CBF2023-2024-2888, and by DGAPA-PAPIIT-UNAM under grant No.\ IA104625. R. R. acknowledges support from a postdoctoral fellowship granted by DGAPA-UNAM.
R.R-A. thanks DGAPA-UNAM, Mexico for support under
grant No. IA101826.
Claude Fable (5.2) and Opus (5.6) were used to assist with manuscript editing and simulation code; the
authors take full responsibility for all results presented in this manuscript.
\end{acknowledgments}

\appendix

\section{Self-energy}
\label{app:G}

With $a_n=N_{\rm cav}^{-1/2}\sum_ke^{-ikn}a_k$, the Laplace transform of the kernel of Eq.~\eqref{eq:kernel} is
\begin{equation}
G_{jl}(s)=\frac{g_0^2}{N_c^2}\sum_{pq}\int_{-\pi}^{\pi}\frac{dk}{2\pi}\,\frac{e^{-ik\nu}}{s+2i\xi\cos k},
\end{equation}
with $\nu=|x_{jp}-x_{lq}|$. With $z=e^{ik}$ the integral runs over the unit circle and has one pole inside it, at $z=\varrho(s)$, whose residue gives Eq.~\eqref{eq:G}. On the two sides of the cut $\varrho\to e^{\mp ik(\omega)}$, which gives Eqs.~\eqref{eq:JK} and \eqref{eq:JKjl}; outside the band $\varrho\to\mathrm{sign}(\omega)\,e^{-\kappa}$ with $\cosh\kappa=|\omega|/2\xi$, and $\bb G(-i\omega)$ is purely imaginary.

\section{Residues}
\label{app:res}

Let $\bb D(s)=(s+i\Delta)\openone+\bb G(s)$ be the matrix inverted in the Laplace transform. At a bound state $\bb D(-i\omega_b)\bb v_b=0$, and $\bb v_b$ is also a left null vector because $\bb D$ is symmetric. Writing $\bb D^{-1}=\bb A/\eta+\ldots$ with $\eta=s+i\omega_b$ and imposing $\bb D\bb D^{-1}=\openone$ order by order gives $\bb A=\bb R_b$ of Eq.~\eqref{eq:R}, without approximation. 

\section{Master equation}
\label{app:me}

The state at time $t$ is $\alpha_G\ket{G,0}+\sum_j\alpha_j(t)\ket{e_j,0}+\sum_k\beta_k(t)\ket{G,1_k}$ with $\alpha_G$ constant. Tracing over the field, the density matrix of the atoms has the elements $\rho_{jl}=\alpha_j\alpha_l^*$, $\rho_{jG}=\alpha_j\alpha_G^*$ and $\rho_{GG}=1-\sum_j|\alpha_j|^2$. Since $\dot{\bm\alpha}=-i\bb W\bm\alpha$ for every initial condition,
\begin{align}
\dot\rho_{jl}&=-i\sum_n\big(W_{jn}\rho_{nl}-\rho_{jn}W^*_{ln}\big),\nonumber\\
\dot\rho_{jG}&=-i\sum_nW_{jn}\rho_{nG},\nonumber\\
\dot\rho_{GG}&=i\sum_{jn}\big(W_{jn}-W_{nj}^*\big)\rho_{nj}.
\end{align}
With $\bb W$ of Eq.~\eqref{eq:W}, the first two lines are the corresponding elements of the commutator and the anticommutator of Eq.~\eqref{eq:exactME}, and the third is the jump term, $\dot\rho_{GG}=\sum_{jl}\Gamma_{jl}\rho_{lj}$, which collects the excitation emitted into the waveguide. The generator is singular at the isolated times at which $\bb U(t)$ is not invertible \cite{BreuerBook2007}.

To second order, note that without coupling the amplitudes evolve freely, $\bm\alpha(t-t')=e^{i\Delta t'}\bm\alpha(t)$. Since $\bb C$ is of second order in the coupling, using this relation in the memory integral of Eq.~\eqref{eq:integro} changes the right-hand side only at fourth order, which gives $\bb W=\Delta\openone-i\int_0^tdt'\,e^{i\Delta t'}\bb C(t')$ and hence Eq.~\eqref{eq:TCL2}.

\section{Decay rate of a quasi-bound state}
\label{app:rate}

Let $\omega_\pm$ be the real solution of $\omega-\Delta-K_\pm(\omega)=0$. Writing the zero of the pole equation as $\omega_\pm+\eta$ and keeping the terms of first order in $\eta$ and $J_\pm$ gives $\eta\,[1-K_\pm'(\omega_\pm)]+iJ_\pm(\omega_\pm)/2=0$, hence Eq.~\eqref{eq:SC}. The factor $r_\pm$ is, to the same order, the residue of the pole. The estimate requires $\Gamma_\pm$ to be small compared with the scale on which $J_\pm$ and $K_\pm$ vary, i.e., with $1/\tau$ and with the distance of the state to the band edge. For a collective mode of $N$ atoms the same steps neglect its mixing with other modes, which vanishes in the Markov limit; this is the origin of the deviations in Table~\ref{tab:chain}.

\section{Numerical methods}
\label{app:num}

The lattice results are obtained by propagating the single-excitation Schr\"odinger equation of Eq.~\eqref{eq:H} for the atoms and a finite array of cavities, with $e^{-iHt}$ applied to the state by a sparse-matrix method. The array is long enough that no photon reflected from its ends returns to the atoms during the simulation (up to $3.4\times10^4$ cavities for $8000$ hopping times). Decay rates are extracted from a linear fit of the logarithm of the population of a collective state at long times. For $g_0=\xi/5$ and $d=6$ the antisymmetric population no longer follows a single exponential, and fits over different time windows give different rates. The time-averaged coefficients of the antisymmetric state quoted in Sec.~\ref{sec:meb} follow from the lattice amplitudes through Eq.~\eqref{eq:Gpm}, averaged over $300<\xi t<3000$, after the initial transient.

The exact poles, shown as symbols in Fig.~\ref{fig:rates} and listed in Table~\ref{tab:chain}, are the zeros of $\det\bb M_+$ continued to the lower half-plane. They are found by a root search in the complex frequency plane, started from an analytical estimate or followed from weak coupling. Equation~\eqref{eq:SC} itself requires the root of a real equation inside the band; when there are several, we take the one with $0<r_\pm\le1$ closest to the Markov frequency. The bound states outside the band are the real roots of the pole equation there, with the residues of Eq.~\eqref{eq:R}.

In Fig.~\ref{fig:exchange}(a) the three bound states that enter Eq.~\eqref{eq:beat} lie at $1.932\,\xi$ (inside the band), $2.043\,\xi$ and $2.010\,\xi$, with residues $0.46$, $0.44$ and $0.63$. The radiated fraction follows from the residues; on the lattice it is the excitation that has left a window of $400$ sites around the atoms at the end of the simulation. In Fig.~\ref{fig:three} the coupling is $g_0=\xi/5$, the dark frequency is $\omega_m=\xi$ and the shifted detuning is $\Delta=\omega_m-K_D=1.010\,\xi$. The example of two atoms with three coupling points each, given at the end of the discussion of Fig.~\ref{fig:exchange}(a) in Sec.~\ref{sec:apps} and not shown in a figure, has relative couplings $1{:}2{:}1$ at points spaced by $8$ sites, with the second atom shifted by $4$ sites, $g_0=0.49\,\xi$ and $\Delta=1.965\,\xi$.

\bibliography{references}
\end{document}